# Inherent Limitations of Complex-Frequency Excitations for Sub-Diffraction Imaging

Vitali Kozlov[1], Jacob Khurgin[2], and Andrea Alù[1,3]

[1] *Photonics Initiative, Advanced Science Research Center, City University of New York, New York, New York 10031, USA*
[2] *Department of Electrical and Computer Engineering, Johns Hopkins University, Baltimore, Maryland 21218, USA*
[3] *Physics Program, Graduate Center, City University of New York, New York, NY 10016, USA*

**Abstract** – Recent work has shown that excitations, oscillating at complex frequencies, of resonant plasmonic films can compensate for material losses, recovering their super-resolution properties. Here, we investigate this phenomenon under white Gaussian noise, revealing a general trade-off between resolution and signal-to-noise ratio, which appears to hinder their use in practical settings. We compare this approach to inverse-filter deblurring, which achieves superior resolution gain, suggesting that synthesizing complex-frequency excitations may not be an optimal way to improve imaging resolution.

The development of metamaterials was spearheaded in their early stages by the proposal that a doubly negative planar slab may operate as a ‘perfect lens’ [1–4]. Such a lens can ideally focus a point source into a point image beyond the resolution limits of conventional imaging systems, leading to super-resolution beyond the diffraction limit. At its core, this effect relies on recovering the non-propagating, exponentially decaying, components of the angular spectrum of the source object, achieved by exciting degenerate polariton modes supported by the metamaterial slab at the angular frequency $\omega_{SPP}$ [5]. In an ideal setup, the planar slab should have permittivity and permeability equal and opposite to the one of the surrounding media, which allows an infinite accumulation of surface modes at the back interface of the slab and correspondingly unlimited resolution. A poor-man superlens, relying only on a negative permittivity material, can also significantly enhance the imaging resolution, despite being limited to the near-field and to one polarization of light [2].

Generally, the resolution of an imaging setup is limited by the wavelength of operation, in compliance with Abbe’s diffraction limit [3,6]. To partially overcome this limitation, digital image postprocessing has also been explored, long before superlenses [7]. However, these approaches are limited by latency, energy consumption and by the available signal-to-noise ratio (SNR). Superlenses in principle address these challenges, and have opened exciting prospects for imaging and lithography [8–10]. However, practical implementations encounter significant challenges, driven by nonlocality [11–13] and material loss [5,13–16], which fundamentally limit the achievable resolution.

Assuming a Lorentzian permittivity for a poor-man superlens material

$$\varepsilon(\omega) = 1 + \frac{\omega_p^2}{\omega_0^2 - \omega^2 - i\omega\gamma}, \tag{1}$$

$\varepsilon(\omega_{SPP}) \approx -1 + 2i\mathbb{q}^{-1}$ at the superlens frequency $\omega_{SPP} = \sqrt{\omega_0^2 + \omega_p^2/2 - (\gamma/2)^2}$, where $\mathbb{q} \equiv \frac{\omega_p^2}{2\gamma\omega_{SPP}}$ is the lens quality factor, which depends on the plasma frequency $\omega_p$, the relaxation rate $\gamma$, and $\omega_0$ is the resonance frequency. The lens quality factor $\mathbb{q}$ describes how close to an ideal poor-man superlens we operate, with larger values indicating improved resolution [17,18].

For *p*-polarized harmonic fields parallel to the optical axis, the 3D imaging of a point dipole in front of such a superlens reduces to an effective 1D azimuthally symmetric problem [18]. The maximum dimensionless wave number that can be efficiently transmitted to the image plane is given by [14,17,19]

$$\mathcal{k}_{max}^{(QCW)} = k_{max}^{(QCW)} d = \max\{\ln(|\mathbb{q}|), \mathcal{k}_{SPP}\}, \tag{2}$$

where $d$ is the slab thickness, $\mathcal{k}_{SPP} = \frac{d\omega_{SPP}}{c}$, $c$ the speed of light and the superscript QCW stands for quasi-continuous wave, since in this analysis we assume a monochromatic regime with finite energy. This cut-off wavenumber effectively determines the width of the point spread function (PSF) of the lens, associated with the imaging resolution performance.

While resolution degradation is usually attributed to material loss, the sign of the quality factor $\mathbb{q}$ does not affect the spatial bandwidth and subsequent resolution in Eq. (2), implying that replacing the material with gain ($\gamma < 0$) results in the same limits. Fundamentally, the physical process limiting resolution is rooted in dephasing between the symmetric and anti-symmetric SPP modes [5]. It is evident from Eq. (2) that, in order to achieve high resolution, we require a large quality factor $|\mathbb{q}| >$ $e^{\mathcal{k}_{SPP}}$, where SiC and silver superlenses achieve factors of about 27 and 5, respectively [17] .

From a practical standpoint, a long continuous wave pulse with many oscillation cycles and finite energy (QCW) operates in the steady-state monochromatic wave regime. For this excitation, the signal-to-noise ratio at the PSF peak is given by [17]

$$SNR = \frac{\mathcal{P}^2 |L_{i3}(-\mathbb{q}^2)|^2}{32\pi d^4 \varepsilon_0^2 \sigma^2 \gamma \ln^2(|\mathbb{q}|)}, \tag{3}$$

where $\sigma$ is the noise spectral density, $\varepsilon_0$ the free-space permittivity and $L_{i3}$ is the $3^{rd}$ order polylogarithm function. In Eq. (3), $\mathcal{P} = \sqrt{\int_{-\infty}^{\infty} |p(t)|^2 dt}$ is the integrated dipole moment of the source, which determines the overall radiated energy. Due to the matched filter theorem [20], for a given superlens this SNR is only a function of the total incoming energy and the noise spectral density. No other waveform with same energy can obtain larger SNR than this continuous wave signal. This property facilitates the use of Eq. (3) for comparing different excitation techniques with equal $\mathcal{P}$, as discussed in the following.

A few years after the conception of the superlens, it was noted that its PSF may sharpen as time evolves once a continuous wave excitation is abruptly switched off in time [21]. Although the amplitude of the peak quickly decays after the switch-off event, the narrowing PSF in the subsequent transient window creates increasingly finer resolution, suggesting that the spatial bandwidth in Eq. (2) is enhanced. While an abrupt switching event corresponds to an excitation spectrum with very high frequencies, for which a proper diffraction limit cannot be well defined, it was later shown that tailored excitations oscillating at complex-valued frequencies (CFWs) [22–24] can indeed enhance the superlens resolution, well beyond the diffraction limit defined for the excitation spectrum [22]. The optimal CFW signal decays exponentially in time as

$$p(\mathcal{t}, \Omega) = 2\mathcal{P} e^{-\mathcal{t}} \sin(\Omega \mathcal{t}) u(\mathcal{t}) \tag{4}$$

where $p(\mathcal{t})$ is the dipole moment of the point source, $\mathcal{t} = \gamma t/2$ and $\Omega = 2\omega_{SPP}/\gamma$ are dimensionless time and frequency, and $u(\mathcal{t})$ is the Heaviside step function enforcing causality by turning on the excitation at $\mathcal{t} = 0$. For super-resolution applications, the idea behind the CFW excitation is to excite the polariton modes in the complex frequency domain, rather than at real frequencies. When evaluated at the optimal complex-valued frequency, the permittivity effectively assumes the real value $-1$ , leading to an infinite $\mathbb{q}$ [22,23] and a resolution gain that increases progressively with time. In the ideal limit of noiseless imaging, this is an interesting route for super-resolution imaging. However, since the temporal amplitude of the PSF decays exponentially following the excitation in (4), the image necessarily dissolves into noise, placing a hard limit on the achievable resolution gain as a function of available SNR.

A few experiments have verified this phenomenon [22,23], while some theoretical studies have raised concerns on its overall physical limitations [25]. Recent investigations into complex-frequency excitations have demonstrated that shot noise may be an inhibiting factor [26], suggesting that this limitation may extend to other types of noise and applications.

Here, we explore the super-resolution performance of a superlens excited by a *p*-polarized dipole, whose electric field in the image plane in the presence of noise is:

$$\begin{aligned} E_p(x, y, t) = \tilde{E}_{PSF}(x, y, t) + n(x, y, t) = \\ S(x, y, t) + I(x, y, t) + n(x, y, t), \end{aligned} \tag{5}$$

where $n(x, y, t)$ is a spatio-temporal Gaussian white noise with spectral density $\sigma$, and $\tilde{E}_{PSF}$ is the field generated by the point dipole, which can be separated into signal and interference contributions. The signal $S$ contains the desirable super-resolution response of the optical transfer function, which stems from the excitation of the polariton resonance at the optimal complex frequency. The interference $I$ includes all remaining contributions, expected to degrade performance, such as contributions from the excitation of branch cuts and other poles of the optical transfer function [18]. Recent work has successfully demonstrated that this contribution can be reduced using higher-order CFW excitations [27]. $\tilde{E}_{PSF}$ can be obtained through the inverse Fourier transform of the optical transfer function, and its amplitude can be approximated in the high-$\mathbb{q}\mathcal{t}$ regime for thin lenses as [18]

$$\left|\tilde{E}_{PSF}(\mathcal{r}, \mathcal{t})\right| \approx |S(\mathcal{r}, \mathcal{t})| \sim \frac{\mathcal{P} e^{-\mathcal{t}}}{8\pi \varepsilon_0 d^3} |\mathbb{L}(\mathcal{r}, \mathbb{q}\mathcal{t})| \tag{6}$$

where $\mathbb{L}(\mathcal{r}, \mathbb{q}\mathcal{t})$ is a slowly varying temporal function containing the spatial dependence of the point spread function in the dimensionless radial coordinate $\mathcal{r} = \frac{1}{d}\sqrt{x^2 + y^2}$. The resulting field in Eq. (6) is shown in Fig. 1 (a,b) as a function of space and time for two different values of $\mathbb{q}$.

The maximum spatial bandwidth of $\tilde{E}_{PSF}$, and therefore the imaging resolution, grows in time in the thin lens limit [18,28]

$$\mathcal{k}_{max}^{(CFW)} = \max\{\ln(|\mathbb{q}\mathcal{t}|), \mathcal{k}_{SPP}\}. \tag{7}$$

This can be observed in Figs. 1(a,b), where the normalized slices of $\tilde{E}_{PSF}$ are plotted at different times demonstrating narrowing widths and improved resolution for good ($\mathbb{q} = 100$, SiC-like) and bad ($\mathbb{q} =$ 4, silver-like) quality superlenses. Eq. (7) follows Eq. (2), highlighting the emergence of an effective $\mathbb{q}_{eff} = \mathbb{q}\mathcal{t}$ that grows with time. This result justifies the claim that the superlens response improves as the CFW excitation evolves into its quasi-steady state, in line with the idea that complex frequency excitations can offset the detrimental effect of material loss [24,29,30]. At dimensionless time $\mathcal{t} = \gamma t/2 = 1$ we find $\mathbb{q}_{eff} = \mathbb{q}$, which suggests that the QCW and CFW achieve the same resolution at this instant, as seen in Fig. 1(d,e), in which we coherently apply the calculated PSFs to a grayscale mask. Past this instant in time, the image resolution for CFW excitation improves compared to QCW.

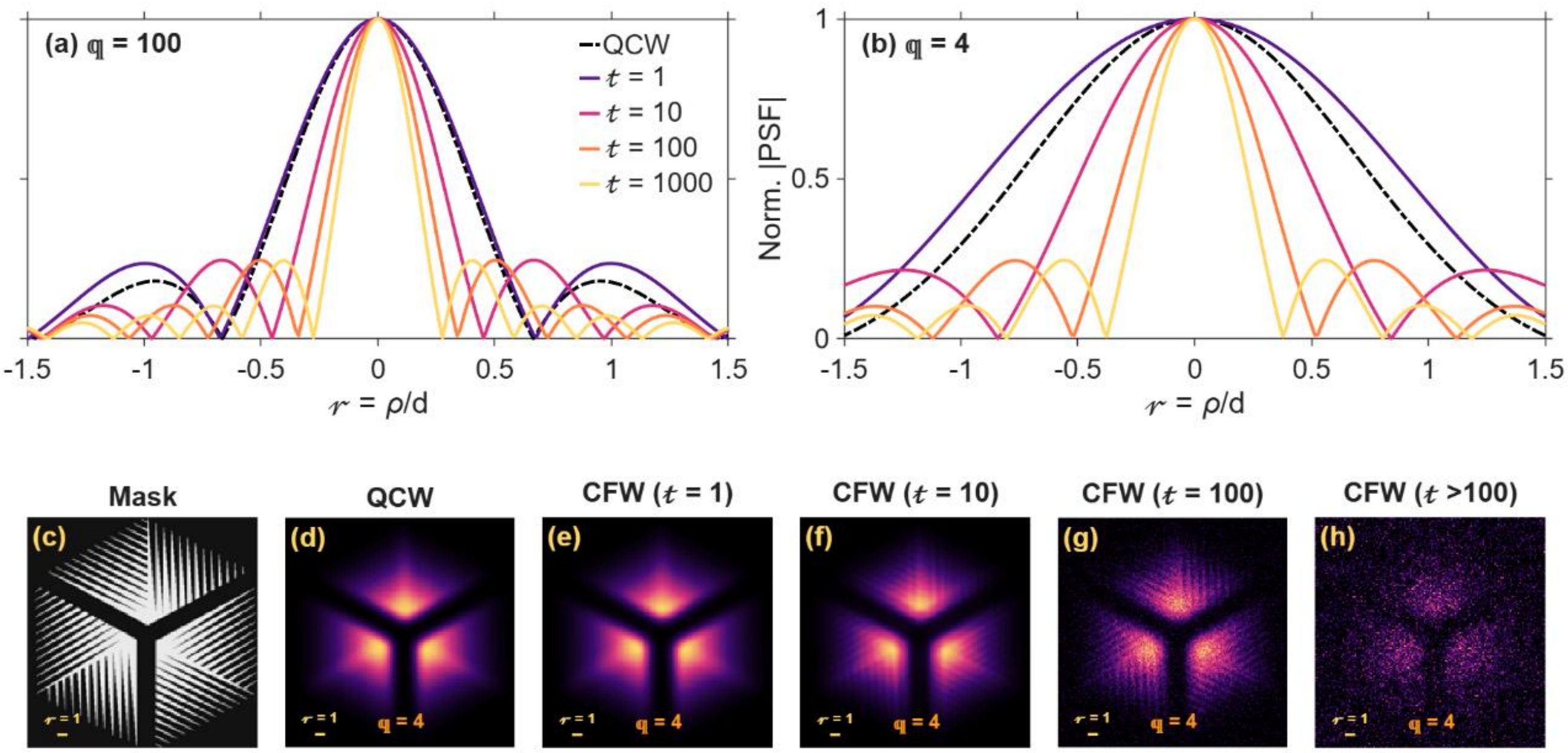

***Figure 1: Imaging with superlenses excited at complex frequencies.*** *(a,b) 1D field PSF slices of the CFW response at different times, compared to the QCW excitation (dashed black lines). (c) Gray-scale intensity mask. (d) Image formed by the mask for QCW excitation of a* $\mathbb{q} = 4$ *superlens. (e)-(h) Normalized images at different times by the same mask for CFW excitation with same total energy in the presence of noise (SNR=850 dB).*

We can analytically evaluate the resolution gain for CFW excitations [17]:

$$\mathbb{G}^{(CFW)} = \frac{\mathcal{k}_{max}^{(CFW)}}{\mathcal{k}_{max}^{(QCW)}} \approx 1 + \frac{\ln\left(\frac{1}{2}\ln(SNR)\right)}{\ln(|\mathbb{q}|)}, \tag{8}$$

where the approximation is valid for large $\mathbb{q}$ and SNR. It can be seen in Fig. 1(d)-(h) that, after dimensionless time $\mathcal{t} = 1$, the image progressively sharpens, reaching maximal spatial resolution around $\mathcal{t} = 100$, corresponding to a resolution gain $\mathbb{G}^{(CFW)} \approx 4.32$, before fading below the noise floor, set here to a large SNR value of 850 dB. This value was chosen to explore the limit in which complex-frequency excitations may pose a good advantage, with the realization that modern electronic systems, even with active cooling measures, cannot achieve more than a few hundred dBs [31]. An important conclusion from Eq. (8) is that good superlenses do not dramatically benefit from the CFW excitation, as seen from the limit $\lim_{\mathbb{q}\to\infty} \mathbb{G}^{(CFW)} = 1$. Fig. 2(a) shows the resolution gain for various lens quality factors and SNR conditions. The doubly logarithmic dependence of the gain on SNR, which stems from the temporal exponential decay of the excitation, implies rather small resolution improvements in realistic settings, with resolution gain exceeding a factor of 3 only for low lens quality factors ($\mathbb{q} \approx 2$), even under favorable conditions ($SNR > 30dB$).

There have been two distinct approaches to CFW excitations: one employing real-time excitations [22] that follow Eq. (4), implying temporal shaping of the excitation signal and hence requiring time-domain measurements; the second one employing a synthetic approach [23], in which the image is reconstructed by post processing real-frequency images collected in amplitude and phase at the relevant real-valued frequencies that compose the spectrum of Eq. (4). The first approach is expected to feature some useful gain in resolution without incurring latency or energy consumption, as discussed above and demonstrated experimentally in [22], with the caveat that the resolution enhancement is limited to time-domain measurements. In [17], we derive an expression of the time-dependent SNR of the CFW envelope, considering practical challenges involved in realistic time-domain imaging setups.

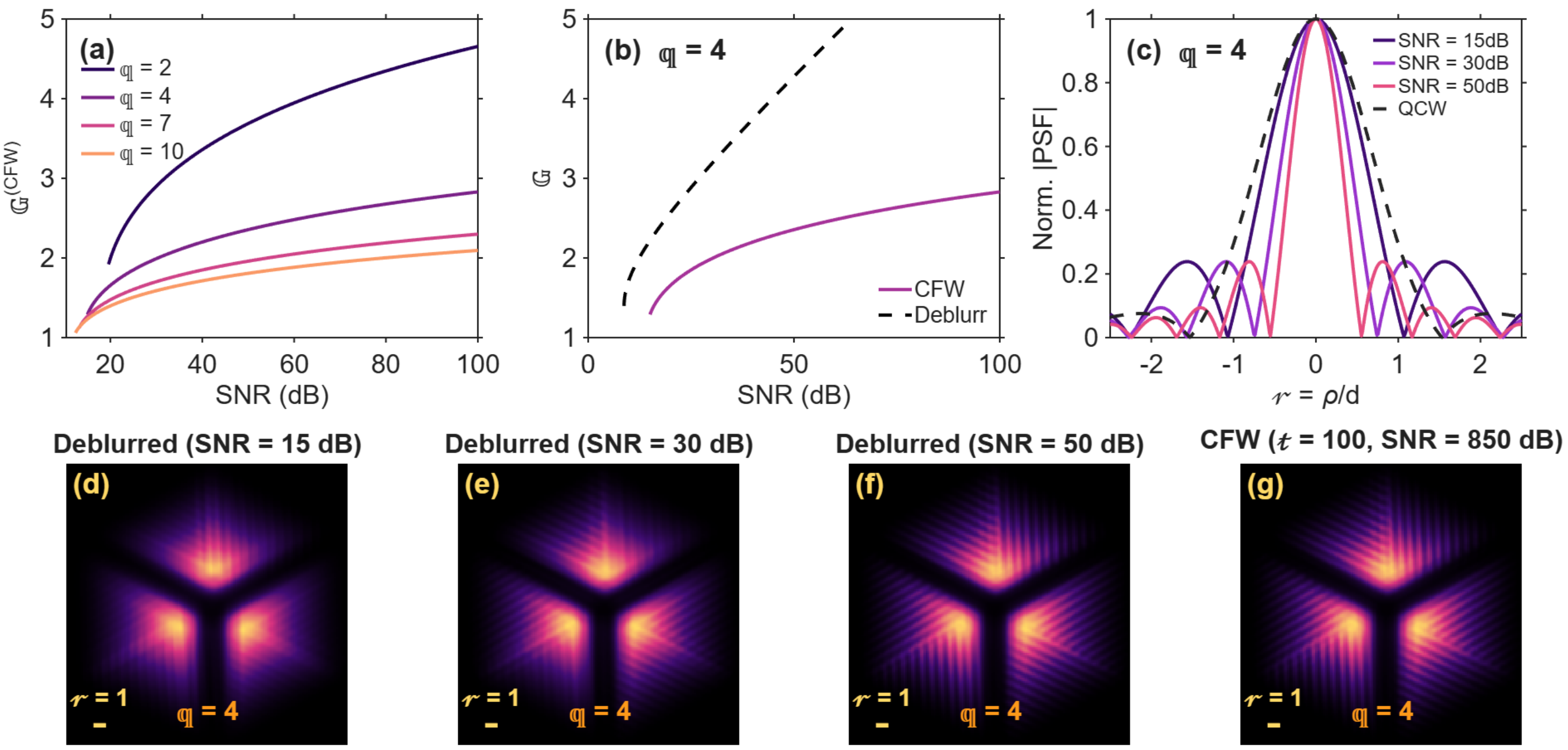

***Figure 2: Comparison between CFW and spatial inverse filter (deblurring) imaging methods.*** *(a) Resolution gain of CFW excitation as a function of SNR and lens quality factor. (b) Resolution gain comparison between the CFW and deblurring methods. (c) Synthesized point spread functions at different SNR conditions using deblurring post processing. (d)-(f) Noiseless deblurred images at different SNR conditions, where (f) corresponds to the same resolution gain of 4.32 as in (g) Noiseless CFW image corresponding to the same scenario as plotted in Fig. 1(g).*

The second approach involves post-processing of real-frequency images to reconstruct the super-resolved CFW image [23]. We show in [17] that this approach suffers from the same SNR degradation as the time-domain approach, with the added complication of invoking latency and energy consumption due to the required post-processing, which imposes significant requirements for phase- and spectrum-resolved imaging, as well as computational resources. This approach should hence be compared with other available digital image postprocessing techniques for improving resolution.

In this context, a straightforward approach for resolution enhancement through digital postprocessing is to employ the spatial inverse filter, or ‘deblurring’ [32], which is implemented by measuring the spatial field produced by a harmonic excitation, transforming it into the angular k-space, and multiplying it by the inverse of the field PSF spectrum as well as the desired narrow synthetic field PSF [17]. In the presence of noise, the narrower the spatial peak of the synthesized PSF is, the broader it is in the angular-frequency domain, which implies an inevitable collection of more noise, reducing the postprocessed SNR. In this approach as well, a high SNR is necessarily traded for resolution gain [17]

$$\mathbb{G}^{(Deblurr)} \approx 1 + \frac{\ln(2SNR)}{4\ln(|\mathbb{q}|)}, \tag{9}$$

where the approximation is valid for large $\mathbb{q}$ and SNR.

The full unapproximated resolution gain is shown in Fig. 2(b) against the CFW gain. The resolution enhancement achieved by deblurring is larger than the one of the CFW across all SNR values, with the asymptotic gain increasing in agreement with Eq. (9) and similar inverse filter formulations [32,33]. Fig. 2(c) shows the synthesized field PSF via the deblurring method as a function of available SNR, with the original field PSF produced by the QCW excitation marked in dark dashed lines. This result resembles the narrowing PSF produced by the CFW method shown in Fig. 1(b). The resulting post-processed images from the same gray-scale mask as in Fig. 1 are plotted in Fig. 2(d)-(f), where larger SNR values enable narrower peaks, resulting in increasingly sharper images. The noise is not included in these images for clarity and visibility, but they all share the same terminal SNR=1. Fig. 2(g) shows the same image as Fig. 1(h) but with noise removed. The last two sharp images are almost identical, while the SNR required for the deblurred image is 50 dB, compared to the 850 dB required in the CFW case.

In conclusion, in this work we explored the use of CFW excitations for super-resolution imaging. While the concept of "virtual gain" provides an elegant perspective on transient dynamics by analogy to non-Hermitian systems, our spatio-temporal analysis clarifies the physical mechanisms at play for super-resolution imaging using CFW excitations. In particular, our results demonstrate that, in the presence of white Gaussian noise, the resolution enhancement observed under CFW excitation fundamentally relies on trading the available SNR for spatial bandwidth. The achievable resolution gain exhibits a double-logarithmic dependence on SNR, limiting the practical advantages of the technique and resulting in modest resolution gains. While selected time-domain applications may benefit from this method, the approach of synthesizing complex-frequency excitations by post-processing phase-resolved real-frequency images appears impractical and a losing proposition compared to other well-established post-processing techniques such as inverse filter deblurring. Other applications relying on synthesized complex frequencies through post-processing, e.g., for sensing [25,29,34,35] may benefit from a thorough noise analysis to compare with other available techniques. Ultimately, while complex-frequency excitations remain a fascinating tool for exploring wave dynamics and mimic gain in passive systems, their application needs to be considered within the context of fundamental noise limits and available SNR.

The authors acknowledge support from the Department of Defense and the Simons Foundation, and fruitful discussions with Philippe Lalanne.

## REFERENCES

[1] J. B. Pendry, Negative Refraction Makes a Perfect Lens, Phys. Rev. Lett. **85**, 3966 (2000).

[2] N. Fang, H. Lee, C. Sun, and X. Zhang, Sub-Diffraction-Limited Optical Imaging with a Silver Superlens, Science (1979). **308**, 534 (2005).

[3] X. Zhang and Z. Liu, Superlenses to overcome the diffraction limit, Nat. Mater. **7**, 435 (2008).

[4] A. Grbic and G. V. Eleftheriades, Overcoming the Diffraction Limit with a Planar Left-Handed Transmission-Line Lens, Phys. Rev. Lett. **92**, 117403 (2004).

[5] B. Zhang and J. B. Khurgin, Eigen mode approach to the sub-wavelength imaging with surface plasmon polaritons, Appl. Phys. Lett. **98**, 263102 (2011).

[6] T. Ito and S. Okazaki, Pushing the limits of lithography, Nature **406**, 1027 (2000).

[7] P. Milanfar, *Super-Resolution Imaging* (CRC Press, 2010).

[8] Z. Liu, H. Lee, Y. Xiong, C. Sun, and X. Zhang, Far-field optical hyperlens magnifying sub-diffraction-limited objects, Science (1979). **315**, 1686 (2007).

[9] W. Srituravanich, N. Fang, C. Sun, Q. Luo, and X. Zhang, Plasmonic Nanolithography, Nano Lett. **4**, 1085 (2004).

[10] I. I. Smolyaninov, Y. J. Hung, and C. C. Davis, Magnifying superlens in the visible frequency range, Science (1979). **315**, 1699 (2007).

[11] C. Ciracì, R. T. Hill, J. J. Mock, Y. Urzhumov, A. I. Fernández-Domínguez, S. A. Maier, J. B. Pendry, A. Chilkoti, and D. R. Smith, Probing the ultimate limits of plasmonic enhancement, Science (1979). **337**, 1072 (2012).

[12] T. Li, V. Nagal, D. H. Gracias, and J. B. Khurgin, Limits of imaging with multilayer hyperbolic metamaterials, Opt. Express **25**, 13588 (2017).

[13] J. B. Khurgin, Ultimate limit of field confinement by surface plasmon polaritons, Faraday Discuss. **178**, 109 (2015).

[14] V. A. Podolskiy and E. E. Narimanov, Near-sighted superlens, Opt. Lett. **30**, 75 (2005).

[15] N. Garcia and M. Nieto-Vesperinas, Left-Handed Materials Do Not Make a Perfect Lens, Phys. Rev. Lett. **88**, 207403 (2002).

[16] M. Nieto-Vesperinas, Problem of image superresolution with a negative-refractive-index slab, Journal of the Optical Society of America A **21**, 491 (2004).

[17] See Supplemental Material at [URL will be inserted by publisher] for extended derivations, (2026).

[18] V. Kozlov, J. B. Khurgin, and A. Alù, Analysis of the Point Spread Function of Superlenses Excited at Complex Frequencies, Submitted to Physical Review B (2026).

[19] D. R. Smith, D. Schurig, M. Rosenbluth, S. Schultz, S. A. Ramakrishna, and J. B. Pendry, Limitations on subdiffraction imaging with a negative refractive index slab, Appl. Phys. Lett. **82**, 1506 (2003).

[20] N. Levanon and E. Mozeson, *Radar Signals* (Wiley, 2004).

[21] A. Archambault, M. Besbes, and J. J. Greffet, Superlens in the time domain, Phys. Rev. Lett. **109**, 097405 (2012).

[22] S. Kim, Y. G. Peng, S. Yves, and A. Alù, Loss Compensation and Superresolution in Metamaterials with Excitations at Complex Frequencies, Phys. Rev. X **13**, 041024 (2023).

[23] F. Guan, X. Guo, K. Zeng, S. Zhang, Z. Nie, S. Ma, Q. Dai, J. Pendry, X. Zhang, and S. Zhang, Overcoming losses in superlenses with synthetic waves of complex frequency, Science (1979). **381**, 766 (2023).

[24] S. Kim, A. Krasnok, and A. Alù, Complex-frequency excitations in photonics and wave physics, Science (1979). **387**, eado4128 (2025).

[25] P. Lalanne and T. Wu, Complex-frequency superlensing faces intrinsic limitations, Optica **13**, 1377 (2026).

[26] J. B. Khurgin, A. Alu, V. Kozlov, and P. Lalanne, Revealing Sharp Spectral Features with Complex Frequency Excitations: Challenges and Opportunities, (2026).

[27] F. Guan, Z. Lin, S. Chen, X. Wen, T. Li, and S. Zhang, High-order virtual gain for optical loss compensation in plasmonic metamaterials, Nat. Phys. **22**, 489 (2026).

[28] A. Rogov and E. Narimanov, Space-Time Metamaterials, ACS Photonics **5**, 2868 (2018).

[29] Q. Cheng and T. Li, Complex-frequency waves: beat loss and win sensitivity, Light Sci. Appl. **13**, 40 (2024).

[30] H. Li, A. Mekawy, A. Krasnok, and A. Alù, Virtual Parity-Time Symmetry, Phys. Rev. Lett. **124**, 193901 (2020).

[31] P. C. D. Hobbs, Ultrasensitive laser measurements without tears, Appl. Opt. **36**, 903 (1997).

[32] G. Derveaux, G. Papanicolaou, and C. Tsogka, Resolution and denoising in near-field imaging, Inverse Probl. **22**, 1437 (2006).

[33] E. L. Kosarev, Shannon’s superresolution limit for signal recovery, Inverse Probl. **6**, 55 (1990).

[34] K. Zeng, C. Wu, X. Guo, F. Guan, Y. Duan, L. L. Zhang, X. Yang, N. Liu, Q. Dai, and S. Zhang, Synthesized complex-frequency excitation for ultrasensitive molecular sensing, eLight **4**, 1 (2024).

[35] F. Guan et al., Compensating losses in polariton propagation with synthesized complex frequency excitation, Nat. Mater. **23**, 506 (2024).